\documentclass[conference]{IEEEtran}
\IEEEoverridecommandlockouts

\usepackage{amsmath,amsfonts}
\usepackage{algorithmic}
\usepackage{algorithm}
\usepackage{array}
\usepackage{textcomp}
\usepackage{stfloats}
\usepackage{url}
\usepackage{verbatim}
\usepackage{graphicx}
\usepackage{float}
\usepackage[most]{tcolorbox}
\usepackage{balance}
\usepackage{multirow}
\usepackage{booktabs}
\usepackage{cite}

\newcommand{\sys}{\textsc{Metis }}
\newcommand{\sysn}{\textsc{Metis}}

\newcommand{\MeanBytes}{\texttt{meanBytes}}
\newcommand{\MinBytes}{\texttt{minBytes}}
\newcommand{\MaxBytes}{\texttt{maxBytes}}
\newcommand{\MedAbsDev}{\texttt{medAbsDev}}
\newcommand{\SkewLength}{\texttt{skewLength}}
\newcommand{\KurtosisLength}{\texttt{kurtosisLength}}

\newcommand{\MeanTBP}{\texttt{meanTBP}}
\newcommand{\VarTBP}{\texttt{varTBP}}
\newcommand{\MedianTBP}{\texttt{medianTBP}}
\newcommand{\KurtosisTBP}{\texttt{kurtosisTBP}}
\newcommand{\SkewTBP}{\texttt{skewTBP}}

\newcommand{\NetworkTotal}{\texttt{network\_total}}
\newcommand{\NetworkIn}{\texttt{network\_in}}
\newcommand{\NetworkOut}{\texttt{network\_out}}
\newcommand{\NetworkExternal}{\texttt{network\_external}}
\newcommand{\NetworkLocal}{\texttt{network\_local}}
\newcommand{\NetworkInLocal}{\texttt{network\_in\_local}}
\newcommand{\NetworkOutLocal}{\texttt{network\_out\_local}}
\newcommand{\MeanBytesOutExternal}{\texttt{meanBytes\_out\_external}}
\newcommand{\MeanBytesInExternal}{\texttt{meanBytes\_in\_external}}
\newcommand{\MeanBytesOutLocal}{\texttt{meanBytes\_out\_local}}
\newcommand{\MeanBytesInLocal}{\texttt{meanBytes\_in\_local}}

\begin{document}

\title{\sysn: What Isolates IoT Heartbeats Does Not Classify User Events}  %

\author{
	\IEEEauthorblockN{
        Nazmus Sakib Akash\IEEEauthorrefmark{1},
        Ioanis Nikolaidis\IEEEauthorrefmark{2},
		Israat Haque\IEEEauthorrefmark{1}}

	\IEEEauthorblockA{
        \IEEEauthorrefmark{1}\textit{Dalhousie University},
		\IEEEauthorrefmark{2}\textit{University of Alberta}\\
}}

\maketitle

\begin{abstract}
Internet-of-Things (IoT) devices are now common, yet extremely  heterogeneous. Despite their heterogeneity, similarities are expected in their traffic patterns given the limited resources of IoT platforms, their simplicity, and the  similar user experience they provide. 
Given, the well--known potential of using traffic fingerprinting to infer user activity from traffic features, the question is warranted as to which features are important for which devices and whether there are commonalities among devices of the same type. We introduce a methodical explainability-based analysis of traffic features to determine features important for downstream classification tasks that use traffic fingerprints. We address both the coarse classification (that separates the continuous ``background''/periodic traffic from user-event based traffic), as well as the more fine-grained separation of specific user activity events. Among our findings, notable is the demonstration that features that provide the best coarse (periodic vs. events) classification are oftentimes different from those that provide the best downstream fine-grained event classification. Additionally, timing-related features did not appear to be important overall.

\end{abstract}


\section{Introduction}
\label{sec:introduction}

Smart-home Internet-of-Things (IoT) devices are now widespread, with 82.1\% of households worldwide expected to own them by 2026~\cite{statista}. Besides being targets of attacks such as Mirai~\cite{mirai}, they generate network traffic that reveals sensitive information about user behavior even when encrypted~\cite{peekaboo,Apthorpe_2019,trafficDiary}, which adversaries can exploit for surveillance, targeted attacks or profiling of household occupants~\cite{Apthorpe_2019,homeSnitch}. Monitoring this traffic, whether to detect anomalies or to make occupants aware of what it reveals, is challenging due to the heterogeneous ecosystem of devices, events, and protocols' traffic patterns with few commonalities. However, there is a key characteristic of the communication, which is the dominant periodic (keep-alive) traffic intermixed with user-triggered event traffic. 

The learning-based approach is common in this traffic analysis, which uses flow- and packet-level features (e.g., byte counts, inter-arrival times) to identify devices, their events, and anomalous behavior. Device-specific models~\cite{peekaboo,homeSnitch,pingpong,homonit} are accurate but do not scale as the number of devices grows~\cite{statista}, whereas device-agnostic models~\cite{batyr_event_classification,protect_morph,behaviot} often generalize poorly to unseen traffic~\cite{pingpong,homonit}. Moreover, high-accuracy event-inference systems~\cite{peekaboo,pingpong,iotAthena,info_exposure} operate on traffic as-is without isolating its periodic component, while the systems that separate it, BehavIoT~\cite{behaviot} and TrafficDiary~\cite{trafficDiary}, use the full feature space without examining which features the separation rests on. Finally, no prior work examines whether the features that suffice for separation also suffice for discriminating individual events. In particular, event-sequence approaches~\cite{userActFromEvents,IoTMosiac} assume that events are already extracted, and explainability has been applied to IoT traffic only for malicious or anomalous behavior~\cite{SHARMA_XAI,GUMMADI_XAI}.

Our motivation is that periodic traffic generally reveals nothing about user interactions or abnormal behavior. Separating it from the rest, which we call \textit{coarse-grained classification}, spares downstream activity-inference or anomaly-detection schemes the overhead of processing it. Specifically, we seek a compact feature set that suffices for this separation. Furthermore, devices of the same type (e.g., smart plugs or bulbs) are expected to share a similar repertoire of user interactions, which raises the question of whether \textit{fine-grained classification}, i.e., inferring individual events, can be performed with the same features. Thus, we investigate the following research questions using an explainability lens.

\noindent\textbf{RQ1:} Which subset of per-device traffic features suffices to separate periodic from event traffic, and how does it vary across devices?\\
\noindent\textbf{RQ2:} Can per-device features be aggregated into device-type feature sets that retain the separation performance of RQ1?\\
\noindent\textbf{RQ3:} Can these device-type feature sets support fine-grained event classification without loss of accuracy?

To answer these questions, we present \sysn, a framework that combines traffic analysis with explainable AI (XAI) in a two-step bottom-up pipeline. First, a density-based clustering model trained on idle traffic (without user events) learns the periodic baseline and SHAP-based explainability~\cite{shap_lundberg} that selects per-device features, which separate periodic from event traffic. These subsets are aggregated into compact device-type feature sets that retain any feature whose relative importance exceeds the threshold for at least one device of that type. Second, the clustering model is retrained on the reduced set, and the separated event traffic is fed into a supervised multiclass classifier for fine-grained event inference. An insertion test then compares the SHAP-derived feature ordering against random orderings to check whether features important for separation are also important for classification. To the best of our knowledge, \sys is the first framework to test whether such explanations transfer from separation to event classification, and its device-type aggregation offers a principled middle ground between per-device and universal models.

We evaluate \sys on traffic from 28 smart-home devices on a controlled testbed~\cite{behaviot}, 25 of which form six device types: plugs, speakers, hubs, bulbs, doorbells, and cameras. Our findings are listed below.
\begin{itemize}
    \item The reduced feature sets separate periodic traffic with at least 98.6\% accuracy on every grouped device, with 16 devices at 100\%.
    \item Downstream event classification is uneven, with macro-F1 ranging from 0.710 down to 0.252. Aggressive separation can remove event classes before classification, e.g., the Echo Show 5 loses seven of its eight.
    \item Features optimized for separation are misaligned with those needed for classification, e.g., a random feature ordering matches or outperforms the SHAP ordering.
    \item The central timing features (mean and median inter-packet intervals) are excluded by five of the six device-type sets during periodic separation, yet can be decisive for classifying events on individual devices.
\end{itemize}
\textit{\sys shows that compact device-type feature sets suffice for the separation an operator must perform at scale, but they must not reusing separation-derived features for downstream event inference. \sys even predicts, before any event classifier is trained, which devices will need their own features, e.g., those whose separation ranking pushes the timing features to the bottom.}

\section{Background}
\label{sec:background}

\textbf{IoT Traffic and Flowbursts.}
Consumer IoT devices communicate with cloud services through residential gateways using standard IP protocols, and the metadata of their encrypted traffic can be captured and analyzed at the gateway or further upstream, e.g., at the ISP~\cite{info_exposure,Apthorpe_2019}. This traffic consists of periodic background traffic (keep-alive heartbeats, status synchronization, telemetry, and other maintenance) and user-event traffic. Heartbeats usually exceed 90--95\% of the traffic, so it is worth treating them as a separate class that is removed before events are analyzed. Because of its volume and variability, traffic is summarized over \textit{flowbursts}: groups of packets separated by no more than a time threshold, each of which may contain heartbeats, events, or both~\cite{behaviot,homonit}. Each flowburst is described by byte-volume, inter-packet timing, and directional statistics, along with its visible header fields (source and destination IP and port, and protocol). As in~\cite{behaviot}, user events are further qualified by their origin, LAN or WAN.

\textbf{Separating Background from Event Traffic.}
Periodicity can be identified without supervision through frequency-domain methods or phase folding. Since \sys operates on flowbursts, it instead uses density-based clustering with DBSCAN~\cite{ester1996density}, which does not require the number of clusters a priori. Periodic behavior produces repeating, similar flowbursts that fall into the same cluster, so a device's overlapping periodic behaviors yield a few large clusters, while isolated low-density points are treated as outliers. Training on an ``idle'' trace, known to contain no user events, captures these background clusters; at inference time, a flowburst far from all of them likely corresponds to a user event. \sys follows this unsupervised periodicity separation idea of BehavIoT~\cite{behaviot}, where the system requires an idle trace for training.

\textbf{Explaining Feature Importance with SHAP.}
SHapley Additive exPlanations (SHAP)~\cite{shap_lundberg} is a model-agnostic framework that attributes a prediction to features by averaging each feature's marginal contribution over all subsets of the other features. The resulting attributions are consistent, comparable across samples, and account for feature interactions. Their sign indicates which class a feature pushes toward, whereas their absolute value is used to rank features by importance. Since exact computation is combinatorial, approximations such as Kernel SHAP~\cite{shap_lundberg} and the Sampling Explainer~\cite{shap-library} are used in practice. We use the Sampling Explainer for two reasons. First, our clustering model outputs hard binary labels, whose abrupt changes at decision boundaries poorly condition the weighted linear surrogate that Kernel SHAP fits. The Sampling Explainer instead estimates contributions directly from differences in model outputs. Second, the Sampling Explainer can use a larger background dataset to marginalize over missing features, preserving the density structure the clustering relies on, whereas Kernel SHAP typically requires compressing the background into a small summary that distorts it~\cite{shap-library}.

\textbf{Threat Model.}
We consider a passive observer at the home gateway that sees the metadata of every device's traffic, but not its encrypted payloads. The observer may be benign, e.g., a security or monitoring service that runs on ISP-managed gateways across many households~\cite{iotInspector}, or adversarial, e.g., a party that controls the gateway or its firmware and profiles the occupants. Both share a vantage point and a goal, inferring device behavior from traffic, so a compact device-type feature set benefits both; in this sense, \sys also serves as an \textit{audit tool} for what such an observer can infer and at what computational cost. Our dataset is captured at this vantage point~\cite{behaviot}, including LAN-internal traffic. An observer further upstream, e.g., within the ISP's network~\cite{iotFinder,haystackNeedles}, sees aggregated traffic behind NAT, so flows must first be attributed to devices by fingerprinting~\cite{deviceRadar,audi,iotFinder,haystackNeedles}. Also, LAN-internal traffic, including the five local directional features (Table~\ref{tab:features}), is not visible at all. Our results are therefore exact for a gateway-sited observer and an upper bound for an upstream one.

\section{Related Work}
\label{sec:related_work}

\textbf{Event Inference from Encrypted IoT Traffic.}
Ren et al.~\cite{info_exposure} showed across 81 devices that passive observers can infer device and user behavior from encrypted traffic. Device-specific systems such as Peek-a-boo~\cite{peekaboo}, PingPong~\cite{pingpong}, and IoTAthena~\cite{iotAthena} classify events with high precision using rich feature sets or handcrafted signatures, but per-device modeling limits their scalability. Charyyev and Gunes~\cite{batyr_event_classification} train supervised models across multiple devices, but neither separate periodic traffic nor provide interpretability, while device-agnostic activity inference~\cite{userActFromEvents,IoTMosiac} assumes that events have already been extracted from traffic. Closest to our work, BehavIoT~\cite{behaviot} and TrafficDiary~\cite{trafficDiary} separate periodic background traffic from user events, using unsupervised clustering and a Random Forest for event classification. None of these works examines which features drive the periodic/event separation, or whether the same features also support distinguishing different events.

\textbf{Device Identification and Security Monitoring.}
Fingerprinting approaches~\cite{sivanathan-network-char,audi,deviceRadar} identify device types or manufacturers from packet sizes, traffic patterns, and activity cycles, and show that periodic communication is highly discriminative. Large-scale systems at network or ISP vantage points~\cite{haystackNeedles,iotFinder,iotInspector} and data-plane fingerprinting such as PoirIoT~\cite{poiriotjournal,poiriotnoms} operate at the same coarse granularity, without visibility into the individual events of each device. Anomaly detectors such as DIoT~\cite{dIoT} and IoTArgos~\cite{ioTArgos} profile device behavior, often per device type, but reduce it to a binary decision and do not retain event-level inference.

\textbf{Explainable IoT Traffic Analysis.}
Explainable AI (XAI) has been applied to IoT traffic mainly for security. Sharma et al.~\cite{SHARMA_XAI} use SHAP to interpret deep-learning intrusion detectors, and Gummadi et al.~\cite{GUMMADI_XAI} propose a SHAP-based anomaly detection framework. These works explain malicious or anomalous traffic only. Explainability has not been used to study benign device behavior, i.e., which features separate periodic from event traffic, which distinguish event types, and how their importance varies across devices and their types. \sys addresses these gaps by jointly studying periodic/event separation and fine-grained event classification through per-device and per-device-type feature explainability.

\section{\sys Design and Implementation}
\label{sec:design}

\sys combines four design choices. (i) \textit{Unsupervised separation:} unlike approaches that treat all traffic uniformly~\cite{peekaboo,batyr_event_classification,info_exposure} or filter it with supervised classifiers that need labeled background traffic~\cite{homeSnitch}, \sys learns each device's periodic baseline from idle traffic with density-based clustering and removes periodic flowbursts before event inference. It needs no per-sample labels, as long as one can provide an event-free idle capture of each device. (ii) \textit{Explainability-guided feature selection:} SHAP~\cite{shap_lundberg} quantifies, separately for each device, how much each feature contributes to the separation, which reduces the feature space that can destabilize clustering and shows whether the learned patterns match the expected device behavior. (iii) \textit{Device-type aggregation:} per-device feature sets are merged bottom-up into one set per device type, a middle ground between a global model, which overlooks device-specific behavior, and per-device models, which do not scale. (iv) \textit{Device-type re-training:} the clustering model is re-trained on each device-type feature set, so the first-pass explainability analysis configures the second-pass separation, whose quality we judge by its effect on downstream event classification.

\subsection{Dataset}
\label{subsec:data}

We evaluate \sys on the BehavIoT dataset~\cite{behaviot}, captured at a home gateway. It includes both the device--cloud and the local-network traffic transported to and through the gateway using Wi-Fi, and it potentially excludes traffic the devices would emit using protocols the gateway could not handle, such as Zigbee or Bluetooth. %
Of the 49 recorded devices, we study the 28 that have a labeled interaction corpus adequate for supervised evaluation, i.e., at least two event classes with at least 30 repetitions each. We form a device type only when at least three devices share a common set of user-facing events, which yields six types covering 25 devices (Table~\ref{tab:devices}). The remaining three devices are kept in all per-device analyses but excluded from device-type aggregation.

\begin{table*}[t]
\caption{Studied IoT devices, their types, and their user events ($\dagger$: excluded from aggregation by device type).}
\label{tab:devices}
\centering
\footnotesize
\setlength{\tabcolsep}{3pt}
\renewcommand{\arraystretch}{1.1}
\newcolumntype{L}[1]{>{\raggedright\arraybackslash}p{#1}}
\begin{tabular}{>{\bfseries\raggedright\arraybackslash}p{1.4cm} L{1.7cm} L{2.2cm} L{2.0cm} L{2.1cm} L{1.9cm} L{2.3cm} L{2.4cm}}
\toprule
Type
  & \textbf{Plug (3)}
  & \textbf{Doorbell (3)}
  & \textbf{Speaker (3)}
  & \textbf{Bulb (5)}
  & \textbf{Hub (4)}
  & \textbf{Camera (7)}
  & \textbf{Ungrouped (3)} \\
\midrule
\multirow{7}{*}{\parbox{1.4cm}{Devices\\(28 total)}}
  & Amazon Plug & ICSEE Doorbell & Echo Show 5 & Bulb1 & Aqara Hub & D-Link Camera & iKettle$^\dagger$ \\
  & TP-Link Plug & Ring Doorbell & Echo Spot & Gosund Bulb & IKEA Hub & Lefun Camera & Meross Door Opener$^\dagger$ \\
  & TWeMo Plug & Ubell Doorbell & Google Home Mini & MagicHome Strip & SmartThings Hub & Microseven Camera & Nest Thermostat$^\dagger$ \\
  &  &  &  & SmartLife Bulb & Switchbot Hub & Ring Camera & \\
  &  &  &  & TP-Link Bulb & & Tuya Camera & \\
  &  &  &  &  &  & Wyze Camera & \\
  &  &  &  &  &  & Yi Camera & \\
\midrule
Events
  & Turn on/off
  & Audio, Photo, Watch, Ring, Recording
  & Disturb on/off, Voice, Volume
  & Color, Turn on/off, Dim, Scene
  & Turn on/off
  & Audio, Photo, Recording, Watch
  & Start, Close, Turn on/off, Temperature \\
\bottomrule
\end{tabular}
\end{table*}

\textbf{Data Categories.}
For each device, the dataset contains two kinds of packet captures. \emph{Controlled-interaction} captures record explicitly triggered events (e.g., turn on/off, voice commands, video streaming), each labeled with its origin: a local app on the LAN, a remote app over the WAN, or a companion voice platform such as Alexa. Every event class is repeated at least 30 times, and each capture also contains the background traffic that co-occurred with the event. The baseline \emph{idle} captures span five consecutive days without user interaction, so the vast majority of their traffic is periodic background traffic~\cite{behaviot}.

\subsection{The \sys Workflow}
\label{subsec:pipeline_overview}

\begin{figure*}[t]
    \centering
    \includegraphics[width=\textwidth]{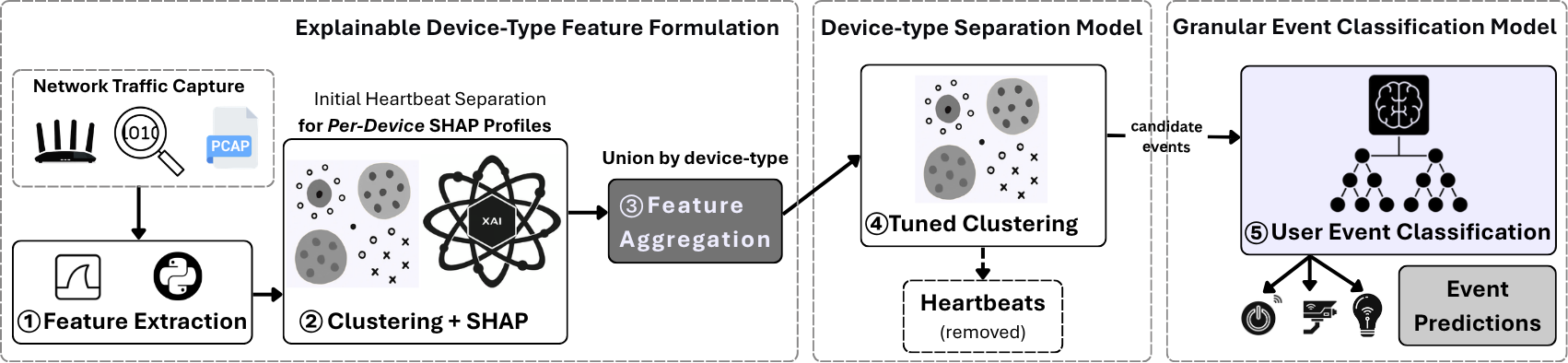}
    \caption{The \sys workflow. In the first pass (Stages 1--3), \sys derives device-type feature sets from per-device traffic. In the second pass (Stage 4), it re-trains the separation model on these feature sets with re-tuned parameters. Stage 5 then classifies the remaining candidate events.}
    \label{fig:workflow}
\end{figure*}

Figure~\ref{fig:workflow} shows the five stages of the workflow. Stages 2--5 are detailed together with their results in Sections~\ref{rq1-answered}--\ref{rq3-answered}.

\textbf{Stage 1: Feature Extraction.}
For each device $d$, \sys parses the captured packets $\mathcal{P}_d$ with TShark~\cite{tshark} and groups them into flows by their 5-tuple (source and destination IP address and port, and protocol). Since a flow can last for hours and interleave periodic and event traffic, \sys splits each flow into \emph{flowbursts}: with packets sorted by timestamp $t(p_i)$, a new flowburst starts whenever
\begin{equation}\label{eq:burst}
  t(p_{i+1}) - t(p_i) > \tau,
\end{equation}
with $\tau = 1$\,s, following~\cite{info_exposure,behaviot}. Flowbursts are the unit of analysis: for each flowburst, \sys computes the 22 statistical features used in prior work~\cite{behaviot,info_exposure,homeSnitch,peekaboo}, derived from packet metadata only, without payload inspection (Table~\ref{tab:features}): byte-volume statistics of packet sizes (frame lengths, headers included), timing statistics of the time between packets (TBP), and directional statistics, i.e., packet counts and mean packet sizes of the traffic exchanged with endpoints outside and inside the LAN. Features are standardized per device using z-scores.

\begin{table}[t]
    \centering
    \small
    \setlength{\tabcolsep}{3pt}
    \renewcommand{\arraystretch}{0.94}
    \begin{tabular}{@{}p{0.48\columnwidth}p{0.49\columnwidth}@{}}
    \toprule
    \textbf{Feature} & \textbf{Description} \\
    \midrule
    \multicolumn{2}{@{}l}{\textit{Byte-volume features group}} \\
    \MeanBytes{} & Mean packet size \\
    \MinBytes{} & Minimum packet size \\
    \MaxBytes{} & Maximum packet size \\
    \MedAbsDev{} & Median abs. deviation of pkt. sizes \\
    \SkewLength{} & Skewness of packet sizes \\
    \KurtosisLength{} & Kurtosis of packet sizes \\
    \midrule
    \multicolumn{2}{@{}l}{\textit{Timing features group}} \\
    \MeanTBP{} & Mean inter-packet interval \\
    \VarTBP{} & Variance of inter-packet intervals \\
    \MedianTBP{} & Median inter-packet interval \\
    \KurtosisTBP{} & Kurtosis of inter-packet intervals \\
    \SkewTBP{} & Skewness of inter-packet intervals \\
    \midrule
    \multicolumn{2}{@{}l}{\textit{Directional features group}} \\
    \NetworkTotal{} & Total packets \\
    \NetworkIn{} & Pkts. from external nodes \\
    \NetworkOut{} & Pkts. to external nodes \\
    \NetworkExternal{} & Pkts. w/ external nodes \\
    \NetworkLocal{} & Pkts. w/ local nodes \\
    \NetworkInLocal{} & Pkts. from local nodes \\
    \NetworkOutLocal{} & Pkts. to local nodes \\
    \MeanBytesOutExternal{} & Mean pkt. size to ext. nodes \\
    \MeanBytesInExternal{} & Mean pkt. size from ext. nodes \\
    \MeanBytesOutLocal{} & Mean pkt. size to local nodes \\
    \MeanBytesInLocal{} & Mean pkt. size from local nodes \\
    \bottomrule
    \end{tabular}
\caption{Flowburst features, grouped by type, with the identifiers used in the SHAP feature-importance figures.}
\label{tab:features}
\end{table}

\textbf{Stage 2: Clustering + SHAP.}
\sys trains DBSCAN~\cite{ester1996density} on each device's idle training flowbursts using all 22 features. DBSCAN assumes no parametric form of heartbeat traffic; it captures the device's periodic behaviors as dense regions of the feature space. Flowbursts of mixed traffic that fall within the neighborhood of a learned cluster are labeled periodic and removed, and the rest are kept as candidate events. SHAP then attributes this separation decision to the features, and the mean absolute SHAP values, aggregated across cross-validation folds, give a ranked importance profile per device (Section~\ref{rq1-answered}).

\textbf{Stage 3: Feature Aggregation.}
For each device, the relative importance (RI) of a feature is its mean absolute SHAP value divided by the largest one of that device. A feature enters the feature set of a device type if its RI exceeds $0.20$, i.e., one fifth of the strongest feature's attribution, for \emph{at least one} device of that type. Taking this union rather than the intersection preserves features that are critical for individual devices, since devices of the same type but from different vendors or with different firmware can exhibit different distinguishing features~\cite{behaviot,sivanathan-network-char} (Section~\ref{rq2-answered}).

\textbf{Stage 4: Tuned Clustering.}
Since, at the previous step, the feature space has changed, the DBSCAN parameters are re-selected by a grid search over $(\epsilon, \mathit{MinPts})$ that maximizes the Dunn index~\cite{Dunn-idx}, averaged across the devices of each type. Each type thus has one feature set and one parameter pair, with which DBSCAN is re-trained on each device's own idle training data to perform the second-pass separation (Section~\ref{rq2-answered}).

\textbf{Stage 5: User Event Classification.}
A Random Forest classifier assigns each candidate event flowburst to a user event and its origin (e.g., \textit{WAN-On} or \textit{LAN-On}). \sys fits one classifier per device, since devices of the same type support overlapping but not identical events and trigger origins; what is shared across a type is the feature set, not the fitted model. It is trained on the labeled interaction data plus a balanced sample of idle flowbursts as a negative class, which absorbs periodic traffic that separation missed~\cite{behaviot}. The classifier uses the same device-type feature set, and an insertion test~\cite{insertion-test} compares adding features in SHAP order against random orders, to test whether the features that matter for separation also matter for classification (Section~\ref{rq3-answered}).

\textbf{Implementation.}
\sys is an offline Python pipeline that uses scikit-learn~\cite{scikitlearn} for clustering, classification, and cross-validation, and the SamplingExplainer of the SHAP library~\cite{shap-library} for explainability. All experiments run on a server with an Intel Xeon Silver 4210R CPU and 32\,GB of RAM.

\textbf{Data Partitioning.} %
During evaluation, interaction captures %
are shuffled and split 80/20 into training and test sets, independently for each device and event class, so that every class appears in both sets. %
Idle captures are split temporally: the first 80\% trains the clustering model, and the remaining 20\% is passed through the trained separation model together with the interaction test set, with the surviving idle flowbursts forming the periodic (negative) class of the downstream test. Event inference is additionally evaluated with capture-grouped, stratified 5-fold cross-validation over five shuffles, so that no repetition contributes flowbursts to both training and evaluation.

\newtcolorbox{takeaway}{enhanced, colback=gray!7, colframe=gray!55, boxrule=0.4pt, arc=1.5pt,
  left=3pt, right=3pt, top=2pt, bottom=2pt, before skip=5pt, after skip=5pt}

\section{The Impact of Device-level Feature Set Reduction (RQ1)}
\label{rq1-answered}

\begin{figure*}[t]
    \centering
    \includegraphics[width=0.9\textwidth]{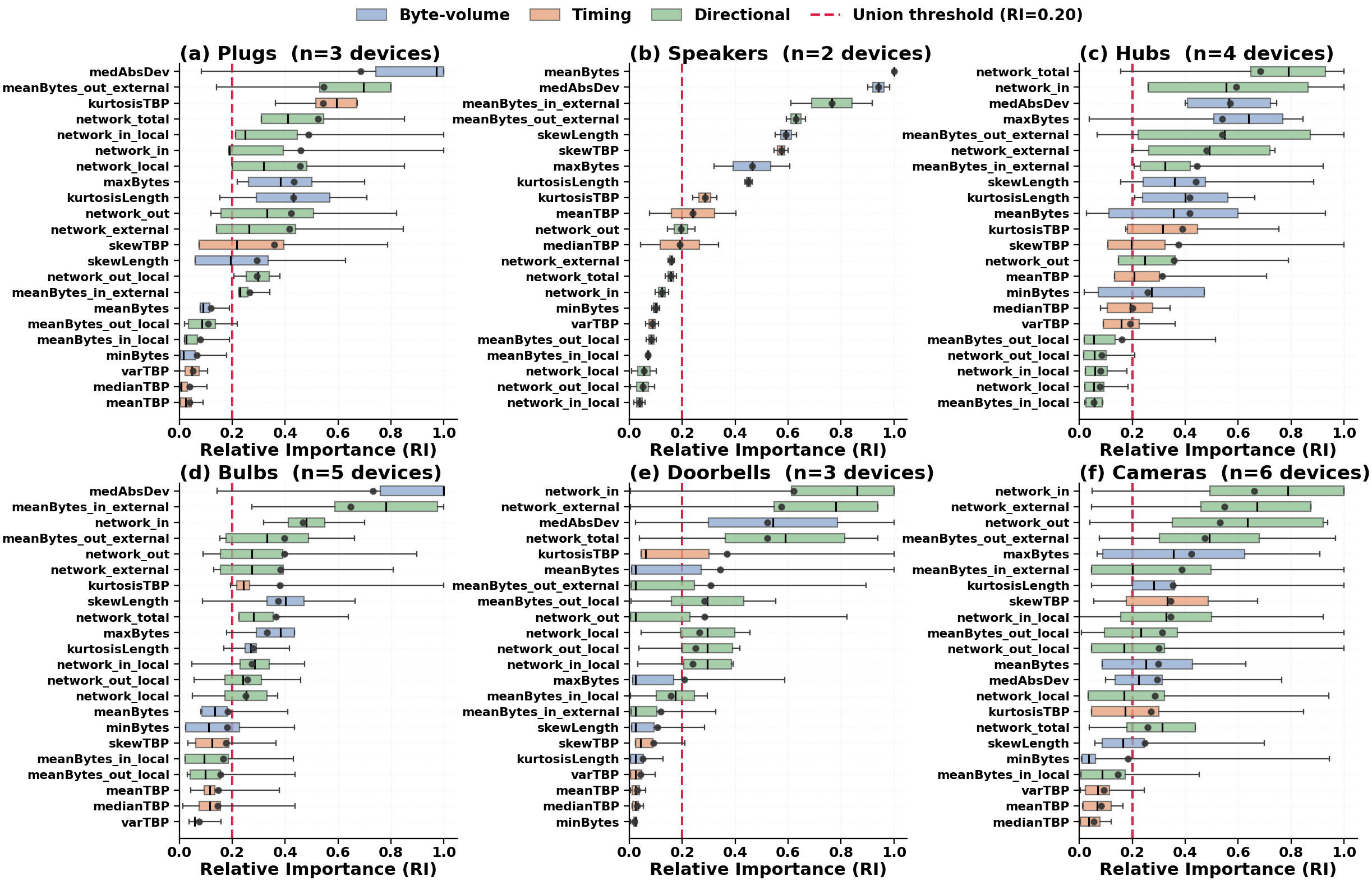}
    \caption{Per-device relative importance (RI) of the 22 flowburst features, grouped by device type. The dashed line marks the union threshold (RI = 0.20): features whose box lies entirely above it are retained for every device of the type, features entirely below it are excluded from the device-type union, and the remaining features are retained whenever a single device of the type crosses it.}
    \label{fig:rq1_boxplot}
\end{figure*}

Figure~\ref{fig:rq1_boxplot} shows, per device type, the distribution of the per-device RI of the 22 features obtained from the first-pass separation (Stage~2). The Google Home Mini, Ring Doorbell, and Ring Camera ($\dagger$) produce zero or near-zero SHAP profiles as the first-pass DBSCAN model fails to converge under the default parameters of~\cite{behaviot}. The Google Home Mini and Ring Camera are excluded from the device-type aggregation; the Ring Doorbell is kept, as the doorbell union depends on its profile. %

\textbf{Within-type heterogeneity.}
How far a union reduces the feature set depends on how many devices a type has and how much their SHAP profiles differ. The six cameras with defined profiles have five distinct top-ranked features (only the Tuya and Wyze Cameras share one, \NetworkIn), so the camera union keeps most of the 22 features. Speakers are the most homogeneous type: \MeanBytes~and \MedAbsDev~reach an RI above 0.90 on both the Echo Show 5 and the Echo Spot, and seven of their top ten features overlap. Both are Amazon devices, hence, this similarity may be vendor- rather than type-driven; since every device of the other five types comes from a different vendor, device count and vendor diversity cannot be told apart in this dataset.

\textbf{Central versus shape timing features.}
The central timing features (\MeanTBP, \MedianTBP) carry little separation signal: their RI stays below 0.11 on all plugs, below 0.10 on all doorbells, and at most 0.164 on the cameras (D-Link Camera). Hubs are the exception: on the SmartThings Hub (RI 0.707/0.344/0.361 for \MeanTBP/\MedianTBP/\VarTBP) and the Switchbot Hub (0.237/0.262/0.204), all three cross the threshold, so the hub union is the only one that retains all three. In contrast, the shape of the timing distribution matters: \SkewTBP~is retained in all six unions, reaching an RI of 1.0 on the SmartThings Hub and 0.674 on the Microseven Camera, and \KurtosisTBP~reaches 1.0 on the TP-Link Bulb. A plausible explanation is that the absolute value of latency varies with network conditions due to access-link speed and round-trip time variations, resulting in a shift of the inter-packet interval distribution. Despite this shift, the shape of the  distribution is not significantly distorted. Hence, central timing features convey little information about the device compared to the shape features of asymmetry and tail weight.

\begin{takeaway}
\textbf{Takeaway (RQ1).} Background traffic is separated mainly by byte-volume dispersion (e.g., \MedAbsDev) and directional statistics, not by central inter-packet timing, on which timer-based separation relies~\cite{behaviot,audi}; hubs are the only exception. A timing signal, when needed, is better captured by the shape of the timing distribution (\SkewTBP, \KurtosisTBP). Excluding central timing should also make separation less sensitive to network conditions, although our dataset covers only one set of conditions.
\end{takeaway}

\section{The Impact of Aggregating Features per Device-type (RQ2)}
\label{rq2-answered}

\begin{figure*}[t]
    \centering
    \includegraphics[width=0.95\textwidth]{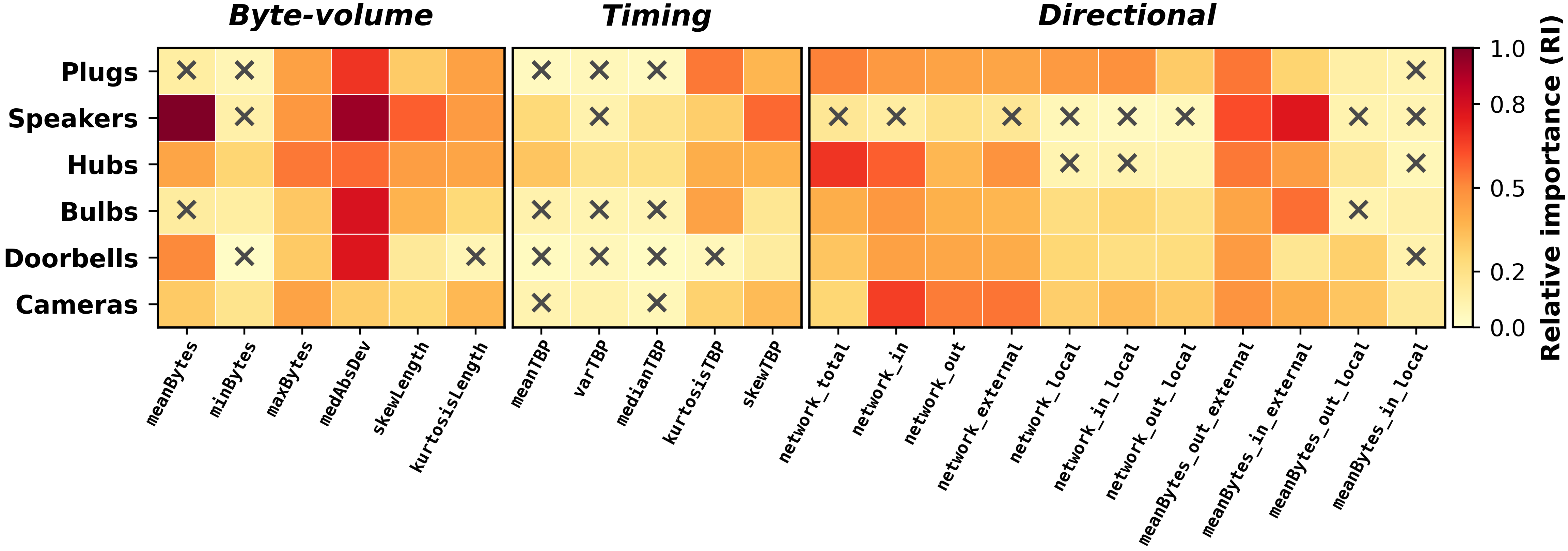}
    \caption{Relative importance (RI) of the 22 features aggregated per device type, grouped into byte-volume, timing, and directional features. $\times$: RI below the 0.20 threshold; the feature is excluded from the device-type union.}
    \label{fig:shap_heatmap}
\end{figure*}

Figure~\ref{fig:shap_heatmap} shows the RI of the 22 features aggregated per device type (Stage~3), and Table~\ref{tab:separation_summary} reports the resulting feature reduction and the second-pass separation (Stage~4). The unions keep between 14 features for speakers (a 36\% reduction) and 20 for cameras (9\%); as discussed in Section~\ref{rq1-answered}, the size of a union tracks the number of devices of a type and the heterogeneity of their profiles.

\textbf{A universal core of features.}
Seven features are retained for all six types: \MaxBytes, \MedAbsDev, \SkewLength, \SkewTBP, \NetworkOut, \MeanBytesInExternal, and \MeanBytesOutExternal. \MedAbsDev~has the highest RI for most types (it dominates for plugs and doorbells, and is second to \MeanBytes~for speakers), which is structurally sensible: heartbeats are machine-generated, fixed-format exchanges with narrow packet-size distributions, whereas user events carry variable payloads such as audio, video, or state changes. Directional features form the largest group in every union except the speakers', with at least eight of the eleven retained, since user events change not only how much a device transmits but also in which direction, e.g., an upload burst to a vendor cloud. Timing features are pruned the most: plugs, bulbs, and doorbells exclude all three central timing features, whereas the hub union retains all five timing features.

\begin{table}[t]
\centering
\footnotesize
\setlength{\tabcolsep}{3pt}
\begin{tabular}{@{}lccccc@{}}
\toprule
\textbf{Type} & \textbf{Devices} & \textbf{Train removal} & \textbf{Idle removal} & \textbf{Features} & \textbf{Reduction} \\
\midrule
Plugs     & 3 & 23--58\% & $>$99.6\%    & 16 & 27\% \\
Speakers  & 3 & 82--99\% & $>$99.2\%    & 14 & 36\% \\
Hubs      & 4 & 3--93\%  & $>$99.2\%    & 19 & 14\% \\
Bulbs     & 5 & 11--35\% & $\geq$99.6\% & 17 & 23\% \\
Doorbells & 3 & 90--96\% & 100.0\%      & 17 & 23\% \\
Cameras   & 7 & 23--82\% & $\geq$98.6\% & 20 & 9\%  \\
\bottomrule
\end{tabular}
\caption{Separation by device type. Train removal: share of the flowbursts in the controlled-interaction training captures removed as periodic (range over the devices of the type). Idle removal: share of the held-out idle flowbursts correctly removed as periodic. Features: size of the device-type union, and its reduction from the 22 features.}
\label{tab:separation_summary}
\end{table}

\textbf{Separation with device-type features.}
The re-tuned models remove at least 98.6\% of the held-out idle flowbursts on every grouped device, and all of them on 16 devices. Doorbells are the only type separated perfectly: their idle traffic consists almost entirely of low-rate keep-alive exchanges, while events produce large audio or video uploads to a vendor cloud, a bimodality that the retained features (e.g., \MedAbsDev, \MeanBytesOutExternal) capture well. Cameras reach the lowest accuracy (98.6\%), consistent with their heterogeneity: their architectures range from cloud-centric to hub-mediated, and some stream continuously at a low rate even when idle, which resembles event streaming. The two removal rates must be read separately: the training-capture removal rate reflects how event-dense a device's interaction captures are, whereas the idle-test removal rate measures separation quality. Among hubs, for instance, the former ranges from 3\% to 93\%, while the latter stays above 99.2\%. The high training removal rates of doorbells (over 90\%) and some speakers (up to 99\%) also confirm that periodic traffic dominates even the captures recorded while events were being triggered.

\begin{takeaway}
\textbf{Takeaway (RQ2).} Device-type feature sets are operationally viable: one feature set and one parameter configuration per type separate background traffic with at least 98.6\% accuracy on a reduced feature space. The reduction, however, is uneven across device types: a homogeneous type such as speakers compresses well (36\%), a heterogeneous one such as cameras little (9\%), and forcing more compression, e.g., through an intersection instead of a union, would discard features crucial for some vendors' devices.
\end{takeaway}

\section{The Impact of Device-type Features on Event Classification (RQ3)}
\label{rq3-answered}

Table~\ref{tab:classification_summary} summarizes the per-device event classifiers (Stage~5) trained on the device-type feature sets. Every macro-F1 is the mean over 25 fits of capture-grouped 5-fold cross-validation; the per-device values are listed in Table~\ref{tab:insertion_tests} (Appendix~\ref{app:rq3_additional_diagnostics}).

\begin{table}[t]
\centering
\footnotesize
\setlength{\tabcolsep}{3pt}
\begin{tabular}{@{}lccl@{}}
\toprule
\textbf{Type} & \textbf{Feat.} & \textbf{Macro-F1 (best/median/worst)} & \textbf{Best device (classes)} \\
\midrule
Plugs     & 16 & 0.502 / 0.407 / 0.296 & Amazon Plug (4) \\
Speakers  & 14 & 0.963 / 0.770 / 0.577 & Google Home Mini$^\dagger$ (2) \\
Hubs      & 19 & 0.494 / 0.419 / 0.258 & IKEA Hub (2) \\
Bulbs     & 17 & 0.577 / 0.305 / 0.252 & TP-Link Bulb (12) \\
Doorbells & 17 & 0.565 / 0.548 / 0.464 & Ring Doorbell$^\dagger$ (7) \\
Cameras   & 20 & 0.710 / 0.447 / 0.360 & Microseven Camera (3) \\
\bottomrule
\end{tabular}
\caption{Event inference by device type: macro-F1 over the devices of each type (capture-grouped 5-fold cross-validation, mean of 25 fits), and the best device with its number of surviving event classes. The Echo Show 5 and Tuya Camera are omitted, as a single event class survives separation. $\dagger$: unreliable SHAP profile (the F1 value remains valid).}
\label{tab:classification_summary}
\end{table}

\textbf{Downstream accuracy varies widely.}
Among devices with at least three surviving event classes, macro-F1 ranges from 0.252 (Bulb1, 12 classes) to 0.710 (Microseven Camera, 3 classes), and 11 devices score at most 0.42. Strong and weak results coexist within a type: the TP-Link Bulb reaches 0.577 over 12 classes, the richest class set in the study, while the other four bulbs stay between 0.252 and 0.331. More classes make the task harder, e.g., the Amazon Plug (4 classes, 0.502) beats the TP-Link Plug (6 classes, 0.407), but class count alone does not determine accuracy, as the 12-class TP-Link Bulb beats every plug and hub. What more classes demand is finer granularity: telling \textit{alexa\_on} from \textit{android\_wan\_on} requires trigger-source cues that features optimized for separation need not capture.

\textbf{Aggressive separation has a cost.}
Removing most of a device's flowbursts as periodic background purifies the classifier's input, but can remove entire event classes: the Echo Show 5 loses seven of its eight classes, the SmartThings Hub two of its four, and the ICSEE Doorbell one of its seven. Where a single class survives (Echo Show 5, Tuya Camera), a nominal macro-F1 of 1.0 reflects task collapse rather than classification quality. We do not claim a general relationship between separation aggressiveness and accuracy, because aggressively and mildly separated devices differ by device type as much as by removal rate.

\begin{figure}[t]
    \centering
    \includegraphics[width=0.85\columnwidth]{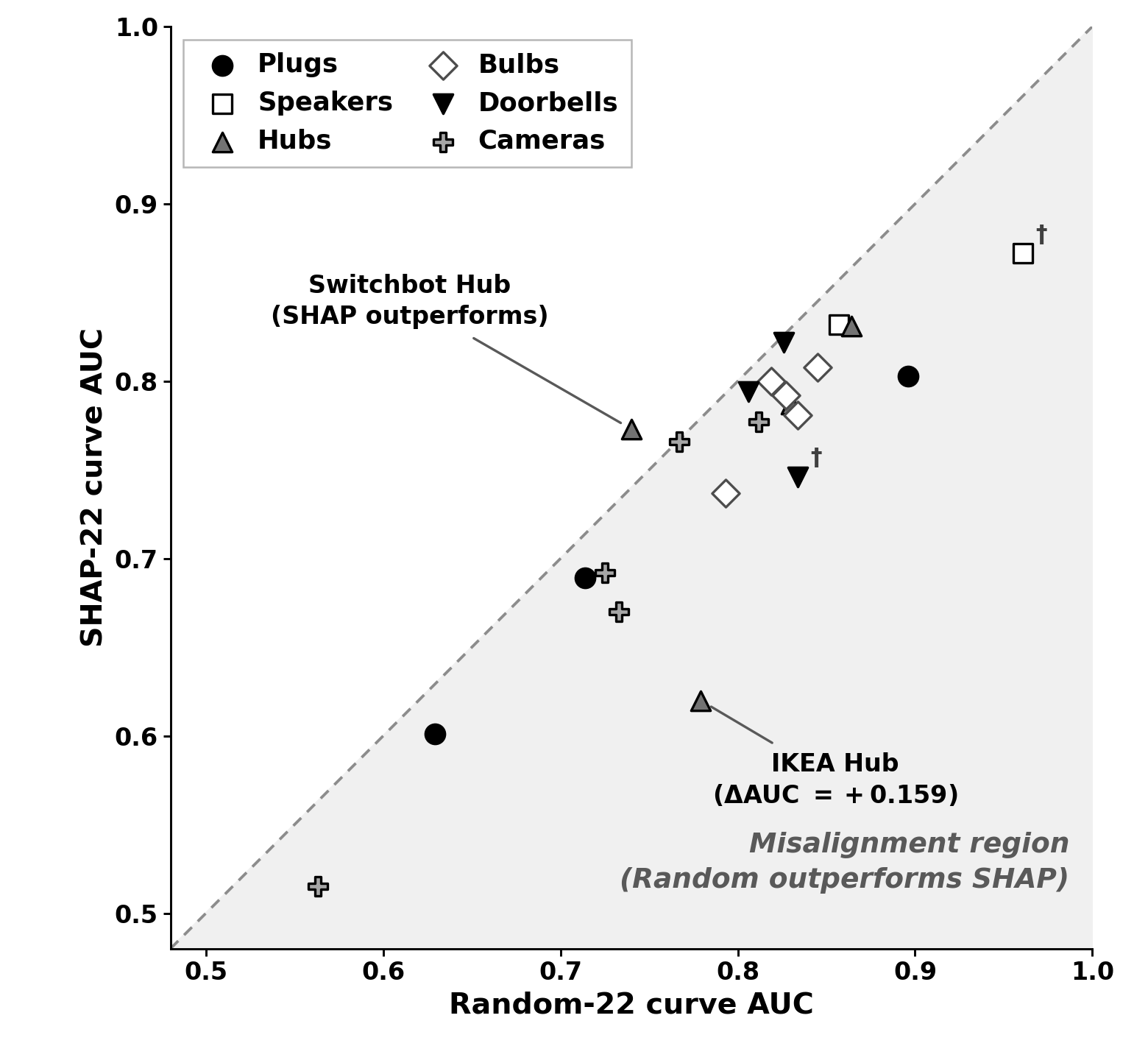}
    \caption{Insertion test: integrated AUC of the classifier when features are inserted in the separation-derived SHAP order (y-axis) or in random order (x-axis, mean of 20 shuffles), for the 22 devices with a defined test and a genuine SHAP profile. Points below the diagonal indicate misalignment. $\dagger$: unreliable SHAP profile.}
    \label{fig:misalignment-scatter}
\end{figure}

\begin{figure*}[t]
  \centering
  \includegraphics[width=0.92\textwidth]{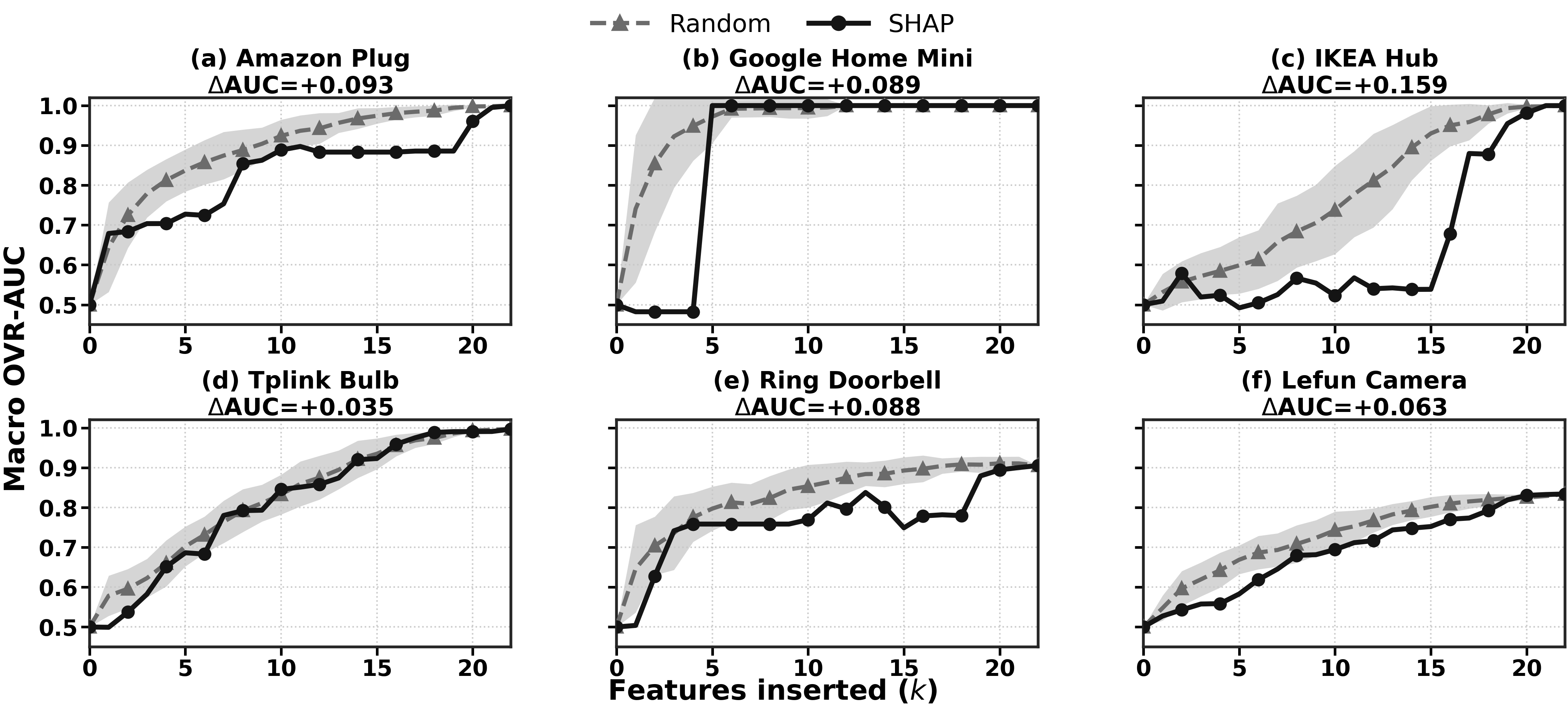}
  \caption{Insertion curves for one device per type: classifier AUC as features are inserted in separation-SHAP order (solid) or in random order (dashed; shaded band: $\pm$1 s.d. over 20 shuffles). The SHAP curve tracks below or matches the random one in all panels; (c) shows the largest misalignment (IKEA Hub) and (d) the mildest among devices with a non-trivial multiclass task (TP-Link Bulb).}
  \label{fig:insertion-tests}
\end{figure*}

\textbf{Separation--classification misalignment.}
The insertion test~\cite{insertion-test} (Figure~\ref{fig:misalignment-scatter}) shows that the separation-derived SHAP ordering is a poor ordering for classification: on 21 of the 22 testable devices, a random ordering matches or outperforms it (mean $\Delta\mathrm{AUC} = +0.043$, maximum $+0.159$ on the IKEA Hub), and only the Switchbot Hub clearly favors SHAP ($-0.033$). The insertion curves (Figure~\ref{fig:insertion-tests}) reveal the mechanism. The Amazon Plug's SHAP curve plateaus at an AUC of about 0.886 until its last three insertions, which are exactly the central timing features ranked last for separation, and the IKEA Hub stays near chance (0.49--0.58) for its first 15 insertions, recovering only as its trailing timing features arrive. Features that separate heartbeats from \emph{any} event do not encode the finer differences \emph{among} events.

\textbf{Central timing as a missing signal.}
A three-curve insertion test (Appendix~\ref{app:three-curve}) prepends the central timing features that a type's union excludes to its feature set. This reduces the misalignment on 12 of the 18 devices with such a prepend: the bulb mean drops from $+0.040$ to $+0.009$, and the Microseven Camera flips from $+0.035$ to $-0.030$, beating the random baseline. It leaves one device unchanged and worsens five, so it diagnoses the problem rather than fixing it in general. Per step, the excluded timing features can carry strong classification signal on their own: \MeanTBP~alone reaches an AUC of 0.754 on the Ring Doorbell at $k=1$, and the camera union's excluded timing pair alone reaches 0.803 on the Microseven Camera at $k=2$. Hubs, whose union retains all five timing features, serve as a control: their 19-feature classifiers match or exceed the full 22-feature ones, and their misalignment ($+0.159$, $+0.044$, $+0.033$, $-0.033$) follows how deep each device's separation ranking places the central timing features. The Switchbot Hub, which ranks them near the top, is the only SHAP-favoring device: its SHAP curve saturates (AUC $\geq 0.92$) by $k=11$, when the random mean is still 0.738, whereas the IKEA Hub, which ranks them last, stays near chance through $k=15$.

\begin{takeaway}
\textbf{Takeaway (RQ3).} Separation-derived feature rankings should not be reused for event classification: random orderings match or beat them on 21 of 22 devices. The compact device-type feature sets lose little information, so they can be kept but should be re-ranked for the downstream task. Central timing features are task-conditional: dispensable for separation, they are decisive for classifying events on some devices, and how deep a device's separation ranking buries them indicates, before any event classifier is trained, whether separation-derived features will transfer.
\end{takeaway}

\section{Conclusion}
\label{sec:conclusion}

We presented \sysn, an explainability-guided framework that studies both the coarse-grained separation of periodic from event traffic and the fine-grained inference of user events in smart-home IoT traffic. Across 28 devices, 25 of which form six device types, compact device-type feature sets, 9--36\% smaller than the original 22 features, separate background traffic with at least 98.6\% accuracy on every grouped device, and with 100\% accuracy on 16 devices. Event inference on these feature sets is uneven, reaching a macro-F1 of 0.710 on the three-class Microseven Camera; higher nominal scores stem from binary or collapsed class sets. Most importantly, separation-derived features do not transfer as they are: on 21 of 22 devices, a random feature ordering matches or beats the separation-derived one, partly because separation pushes aside central timing features that matter for classifying events. This lesson extends to any two-stage system that filters traffic with a light coarse-grained classifier before an expensive fine-grained one: the first stage's feature analysis should be tested, not assumed, before the second stage reuses it. \sys thus provides an interpretable basis for device-type traffic analysis and privacy auditing.

\textbf{Limitations and future work.}
Our evaluation relies on a single testbed dataset with three to seven devices per type, captured under one set of network conditions; to our knowledge, no other public dataset offers comparable idle and per-event captures for a similarly sized device population. Future work will (i) re-rank or extend the device-type feature sets for event classification, e.g., through task-aware or multi-objective feature selection, (ii) compare other downstream classifiers, and (iii) use the reduced feature sets for \emph{targeted} traffic obfuscation: if a defender knows which few features an observer relies on, only those need to be perturbed, instead of shaping all of every device's traffic~\cite{Apthorpe_2019,protect_morph}, which is costly, especially for resource-constrained devices.

\bibliographystyle{IEEEtran}
\bibliography{sample-base-short}

\appendix

\section{Additional RQ3 Diagnostics}
\label{app:rq3_additional_diagnostics}

Table~\ref{tab:insertion_tests} lists, per device, the separation, classification, and insertion-test results summarized in Section~\ref{rq3-answered}.

\begin{table*}[t]
\centering
\footnotesize
\setlength{\tabcolsep}{4.5pt}
\renewcommand{\arraystretch}{0.95}
\begin{tabular}{@{}llcccccccc@{}}
\toprule
& & & & & \multicolumn{3}{c}{\textbf{Insertion test (integrated AUC)}} & \multicolumn{2}{c}{\textbf{Three-curve test}} \\
\cmidrule(lr){6-8}\cmidrule(l){9-10}
\textbf{Type} & \textbf{Device} & \textbf{Classes} & \textbf{Train removal} & \textbf{Macro-F1 (CV)} & \textbf{SHAP} & \textbf{Random} & $\boldsymbol{\Delta}$\textbf{AUC} & $\mathbf{S_{red}}$ & $\boldsymbol{\Delta_{red}}$ \\
\midrule
\multirow{3}{*}{Plugs} & Amazon Plug & 4 & 45.8\% & 0.502\,$\pm$\,0.091 & 0.803 & 0.896 & +0.093 & 0.849 & +0.047 \\
 & TP-Link Plug & 6 & 23.3\% & 0.407\,$\pm$\,0.029 & 0.689 & 0.714 & +0.025 & 0.689 & +0.026 \\
 & TWeMo Plug & 6 & 57.4\% & 0.296\,$\pm$\,0.032 & 0.601 & 0.629 & +0.028 & 0.613 & +0.015 \\
\midrule
\multirow{3}{*}{Speakers} & Echo Show 5 & 1/8 & 99.2\% & --- & --- & --- & --- & --- & --- \\
 & Echo Spot & 8 & 97.3\% & 0.577\,$\pm$\,0.202 & 0.832 & 0.857 & +0.025 & 0.834 & +0.023 \\
 & Google Home Mini$^\dagger$ & 2 & 81.9\% & 0.963\,$\pm$\,0.048 & 0.872 & 0.961 & +0.089 & 0.902 & +0.059 \\
\midrule
\multirow{4}{*}{Hubs} & Aqara Hub & 4 & 66.9\% & 0.382\,$\pm$\,0.071 & 0.831 & 0.864 & +0.033 & 0.798 & --- \\
 & IKEA Hub & 2 & 17.7\% & 0.494\,$\pm$\,0.082 & 0.620 & 0.779 & +0.159 & 0.589 & --- \\
 & SmartThings Hub & 2/4 & 92.6\% & 0.456\,$\pm$\,0.187 & 0.787 & 0.830 & +0.044 & 0.703 & --- \\
 & Switchbot Hub & 4 & 3.2\% & 0.258\,$\pm$\,0.030 & 0.773 & 0.740 & $-$0.033 & 0.744 & --- \\
\midrule
\multirow{5}{*}{Bulbs} & Bulb1 & 12 & 34.5\% & 0.252\,$\pm$\,0.035 & 0.808 & 0.845 & +0.037 & 0.856 & $-$0.011 \\
 & Gosund Bulb & 12 & 16.5\% & 0.331\,$\pm$\,0.042 & 0.781 & 0.834 & +0.053 & 0.802 & +0.032 \\
 & SmartLife Bulb & 12 & 10.6\% & 0.263\,$\pm$\,0.018 & 0.737 & 0.793 & +0.057 & 0.802 & $-$0.009 \\
 & TP-Link Bulb & 12 & 14.0\% & 0.577\,$\pm$\,0.029 & 0.792 & 0.827 & +0.035 & 0.771 & +0.056 \\
 & MagicHome Strip & 12 & 13.6\% & 0.305\,$\pm$\,0.023 & 0.800 & 0.819 & +0.019 & 0.840 & $-$0.021 \\
\midrule
\multirow{3}{*}{Doorbells} & ICSEE Doorbell & 6/7 & 94.7\% & 0.464\,$\pm$\,0.054 & 0.794 & 0.806 & +0.012 & 0.747 & +0.059 \\
 & Ring Doorbell$^\dagger$ & 7 & 90.4\% & 0.565\,$\pm$\,0.116 & 0.746 & 0.834 & +0.088 & 0.792 & +0.042 \\
 & Ubell Doorbell & 9 & 95.9\% & 0.548\,$\pm$\,0.046 & 0.822 & 0.826 & +0.004 & 0.737 & +0.089 \\
\midrule
\multirow{7}{*}{Cameras} & D-Link Camera & 3 & 79.1\% & 0.402\,$\pm$\,0.036 & 0.515 & 0.563 & +0.048 & 0.538 & +0.025 \\
 & Lefun Camera & 6 & 61.9\% & 0.480\,$\pm$\,0.031 & 0.670 & 0.733 & +0.063 & 0.661 & +0.072 \\
 & Microseven Camera & 3 & 22.8\% & 0.710\,$\pm$\,0.028 & 0.777 & 0.812 & +0.035 & 0.841 & $-$0.030 \\
 & Ring Camera$^\dagger$ & 6 & 82.0\% & 0.665\,$\pm$\,0.073 & --- & --- & --- & --- & --- \\
 & Tuya Camera & 1 & 45.8\% & --- & --- & --- & --- & --- & --- \\
 & Wyze Camera & 8 & 74.1\% & 0.360\,$\pm$\,0.026 & 0.692 & 0.725 & +0.033 & 0.700 & +0.024 \\
 & Yi Camera & 8 & 72.6\% & 0.413\,$\pm$\,0.026 & 0.766 & 0.767 & +0.000 & 0.739 & +0.028 \\
\bottomrule
\end{tabular}
\caption{Per-device results. Classes: event classes surviving separation (surviving/total where some are lost). Train removal: share of training flowbursts removed as periodic by the second-pass separation. Macro-F1: mean $\pm$ s.d. over 25 fits of capture-grouped 5-fold cross-validation (undefined when a single class survives). Insertion test: integrated macro one-vs-rest ROC-AUC as features are inserted in separation-SHAP order or in random order (mean of 20 shuffles), with $\Delta\mathrm{AUC} = \mathrm{Random} - \mathrm{SHAP}$ (positive: misalignment). Three-curve test: $S_{red}$ is the AUC of the timing-prepended ordering (for hubs, the SHAP ordering restricted to the 19-feature union) and $\Delta_{red} = \mathrm{Random} - S_{red}$, not reported for hubs. The Ring Camera is omitted from the insertion tests because its SHAP ordering is a placeholder. $\dagger$: unreliable SHAP profile.}
\label{tab:insertion_tests}
\end{table*}

\subsection{Insertion Tests and Separation--Classification Misalignment}
\label{app:sep-class-mis}
\label{app:insertion_tests}

The misalignment has a principled explanation. The SHAP analysis of Section~\ref{rq1-answered} ranks features for a binary task, separating periodic from non-periodic flowbursts. The features that achieve this best, e.g., \MedAbsDev, \MaxBytes, and \NetworkOut, capture the gross statistical difference between heartbeats and \emph{any} user-driven traffic, but not the finer differences between events, e.g., a color change versus a brightness change, or a LAN- versus a WAN-triggered turn-on. The insertion curves make this concrete. The Amazon Plug's SHAP curve plateaus at an AUC of 0.883--0.886 from $k=12$ to $k=19$ and recovers to 0.9997 only over its last three insertions, which are \VarTBP, \MedianTBP, and \MeanTBP, whereas the random ordering reaches 0.957 by $k=13$. The IKEA Hub stays near chance (0.49--0.58) through its first 15 insertions, i.e., all of its byte-volume and directional features, and recovers only as its timing features arrive: 0.678 at $k=16$ (\MeanTBP), 0.880 at $k=17$ (\KurtosisTBP), and 1.000 at $k=21$ (\VarTBP).

\subsection{Three-Curve Insertion Test}
\label{app:three-curve}

To test whether the exclusion of central timing features causes the misalignment, a third curve inserts the excluded timing features first, followed by the device-type union in separation-SHAP order, evaluated on a Random Forest trained on exactly that schema. For plugs, bulbs, doorbells, and speakers, \MeanTBP, \MedianTBP, and \VarTBP~are prepended (19, 20, 20, and 17 features, respectively); for cameras, whose union excludes only \MeanTBP~and \MedianTBP, the prepend spans all 22 features, so the comparison concerns the ordering only. Hubs retain all five timing features, so their third curve restricts the separation-SHAP ordering to the 19-feature union.

\textbf{Plugs and bulbs.} Prepending recovers about half of the gap for the Amazon Plug ($+0.093 \rightarrow +0.047$) and the TWeMo Plug, and leaves the TP-Link Plug unchanged. The timing features are not sufficient on their own: at $k=3$, the Amazon Plug's prepended curve (0.768) barely exceeds random (0.779), yet together with the top union features it reaches 0.987 by $k=11$. For the five bulbs, which share one 17-feature union, the mean misalignment drops from $+0.040$ to $+0.009$, with the sign flipping for three bulbs. The TP-Link Bulb worsens, as its ordering already starts with a timing shape feature (\KurtosisTBP), and at full insertion the reduced classifier matches the full one within $\pm$0.002 AUC on every bulb: the misalignment lies in the ordering, not in the union's size.

\textbf{Doorbells and speakers.} For the ICSEE and Ubell Doorbells, prepending hurts, validating the timing exclusion for both tasks. The Ring Doorbell is the counterexample: \MeanTBP~alone reaches an AUC of 0.754 at $k=1$, and the reduced classifier (0.927) exceeds the full one (0.905). Since the prepend order is fixed rather than SHAP-derived, this reading holds despite the device's unreliable profile. On the Echo Spot, the prepended curve beats the random mean at all 17 steps, although its integrated gap closes only slightly ($+0.025 \rightarrow +0.023$).

\textbf{Cameras.} Prepending flips the Microseven Camera from $+0.035$ to $-0.030$ (0.841, above random at 0.812) and closes about half and a quarter of the gaps for the D-Link and Wyze Cameras, but worsens the Lefun and Yi Cameras; a fixed rule to always retain timing features would therefore not help every device.

\textbf{Hubs as a control.} The four hubs share an identical union and differ only in their separation-derived orderings. Their 19-feature classifiers match or exceed the 22-feature ones at full insertion, so the union loses nothing, and their misalignment ($+0.159$, $+0.044$, $+0.033$, $-0.033$) follows how deep the ordering places the central timing features. The IKEA Hub ranks the whole timing block 16th to 21st, whereas the Switchbot Hub ranks \KurtosisTBP, \MedianTBP, \MeanTBP, and \VarTBP~3rd, 6th, 8th, and 9th; it is saturated (AUC $\geq 0.92$) by $k=11$, when the random mean is 0.738.

\end{document}